\documentclass[11pt]{article}
\usepackage[utf8]{inputenc}
\usepackage[left=1in, right=1in, bottom=1.15in, top=1.1in]{geometry}

\usepackage{color}
\usepackage{soul}
\usepackage{MG}
\usepackage{microtype}

\hypersetup{
  pdftitle={Tarski Fixed Points in Quasipolynomial Time},
  pdfauthor={Xi Chen, Ruiquan Gao, Yuhao Li, Mihalis Yannakakis}
}

\newcommand{\ceil}[1]{\left\lceil #1 \right\rceil}
\newcommand{\floor}[1]{\left\lfloor #1 \right\rfloor}

\title{Tarski Fixed Points in Quasipolynomial Time}
\author{
Xi Chen\\Columbia University\\\href{mailto:xichen@cs.columbia.edu}{\nolinkurl{xichen@cs.columbia.edu}}
\and Ruiquan Gao\\Stanford University\\\href{mailto:ruiquan@cs.stanford.edu}{\nolinkurl{ruiquan@cs.stanford.edu}}
\and Yuhao Li\\Columbia University\\\href{mailto:yuhaoli@cs.columbia.edu}{\nolinkurl{yuhaoli@cs.columbia.edu}}
\and Mihalis Yannakakis\\Columbia University\\\href{mailto:mihalis@cs.columbia.edu}{\nolinkurl{mihalis@cs.columbia.edu}}
}
\date{}

\begin{document}
\pagenumbering{roman}
\maketitle
\thispagestyle{empty}

\begin{abstract}
\centering
We give a $(\log n)^{O(\log^2 k)}$-time algorithm for finding a Tarski fixed point over~$[n]^k$.\par
\end{abstract}

\clearpage
\pagenumbering{arabic}
\section{Introduction}\label{sec:problem}

Tarski's fixed point theorem~\cite{Tar55} states that every monotone function from a complete lattice to itself has a fixed point.
Moreover, the fixed points form a complete lattice; in particular, there is a least and a greatest fixed point.
Unlike other classical fixed point theorems such as Brouwer's, which are topological in nature, Tarski's theorem is purely order-theoretic, and it has found applications of a rather different nature.
Already Tarski's original paper gave applications to set theory and topology; later applications include the semantics of programming languages~\cite{SS71}, static program analysis~\cite{CC77}, and games with strategic complementarities in economics~\cite{Top79,MR90}.

We study the following computational problem $\Tarski(n,k)$ of finding a Tarski fixed point on the $k$-dimensional grid~$[n]^k$:\footnote{%
  For a positive integer $n$, let $[n]=\{1,\ldots,n\}$.
  We equip $[n]^k$ with the coordinatewise partial order, writing $x\preceq y$ if $x_i\le y_i$ for every $i\in[k]$.
  A function $f\colon[n]^k\to[n]^k$ is said to be \emph{monotone} if $x\preceq y$ implies $f(x)\preceq f(y)$.}

\begin{definition}[$\Tarski(n,k)$]\label{def:tarski}
Given oracle access to a monotone function $f\colon[n]^k\to[n]^k$, where each query at a point $x$ returns the entire vector $f(x)$, find a point $x\in[n]^k$ such that $f(x)=x$.
\end{definition}

\noindent
Throughout, polynomial and quasipolynomial bounds for $\Tarski(n,k)$ are in terms of $k$ and $\log n$, or equivalently, in terms of $\log(n^k)$, the logarithm of the size of the grid.

The main motivation for studying $\Tarski$ comes from~\cite{EPRY20}, which connected it to several problems whose polynomial-time solvability has long been open.
In particular, finding a pure Nash equilibrium of a supermodular game is polynomial-time equivalent to $\Tarski$.
Moreover, computing the values of Condon's simple stochastic games and approximating the values of Shapley's stochastic games both reduce to $\Tarski$ in polynomial time, and by standard reductions, so do parity games and mean-payoff games.
Further connections have since been found; for example, \cite{GHH21} showed that \textsc{Arrival} also reduces to $\Tarski$.

Our main result is a quasipolynomial-time algorithm for $\Tarski$.\footnote{%
  We count each oracle query as one step and measure all other computation in bit operations.}

\begin{theorem}\label{thm:main}
There is a deterministic algorithm for $\Tarski(n,k)$ whose query complexity and time complexity are both bounded by
\[
    (\log n)^{O(\log^2 k)}.
\]
\end{theorem}

Combined with the reductions above, \Cref{thm:main} yields, in a unified way, quasipolynomial-time algorithms for all of these problems.
In particular, it gives the first quasipolynomial-time algorithm for finding a pure Nash equilibrium of a supermodular game.

On the lower-bound side, \cite{CGLRY26} showed that every algorithm for $\Tarski(n,k)$, even randomized, requires $(\log n/\polylog(k))^{\Omega(\log k)}$ queries.
Together with \Cref{thm:main}, this pins down the complexity of finding a Tarski fixed point as quasipolynomial.
A gap remains in the exponent of $\log n$, between $\Omega(\log k)$ and $O(\log^2 k)$; closing it is an interesting direction for future work.

Finally, \Cref{thm:main} has an implication for $\mathsf{TFNP}$.
It is known that the total search version of $\Tarski$ lies~in $\mathsf{PLS}\cap\mathsf{PPAD}=\mathsf{CLS}$~\cite{EPRY20,FGHS23}.
To the best of our knowledge, $\Tarski$ is the first problem in black-box $\mathsf{TFNP}$ whose query complexity is known to be superpolynomial but also at most quasipolynomial.
It would be interesting to understand what structural properties of a total search problem give rise to such intermediate complexity, making it hard, but not too hard.

\subsection{History of the problem}

The query complexity of $\Tarski(n,k)$ was first studied by~\cite{DQY11}, which gave an $O(\log^k n)$-query algorithm by recursive binary search.
In addition to the results mentioned above, \cite{EPRY20} proved a matching $\Omega(\log^2 n)$ lower bound for $k=2$.
It was then widely believed that $O(\log^k n)$ might be optimal for every constant~$k$.
Surprisingly, \cite{FPS22} gave an $O(\log^2 n)$-query algorithm for $k=3$ (see also~\cite{HL26} for an alternative $O(\log^2 n)$-query algorithm) and, more generally, an $O(\log^{2\lceil k/3\rceil} n)$-query algorithm.
The upper bound was subsequently improved to $O(\log^{\lceil (k+1)/2\rceil} n)$ by~\cite{CL22}, and then to $O(\log^{\lceil (k-1)/3\rceil+1} n)$ by~\cite{CLY26}; in particular, the latter gives an $O(\log^2 n)$-query algorithm for $k=4$, matching the lower bound of~\cite{EPRY20}.
On the lower-bound side, \cite{BPR25b} proved an $\Omega(k\log^2 n/\log k)$ lower bound for randomized algorithms.
All of these upper bounds are of the form $(\log n)^{\Omega(k)}$, while all of these lower bounds are polynomial in $k$ and $\log n$, leaving open whether $\Tarski$ admits a polynomial-query algorithm.

Recently, \cite{CGLRY26} showed that for every $k\ge 3$, any randomized algorithm for $\Tarski(n,k)$ requires $(\log n/\polylog(k))^{\frac12\lceil\log k\rceil}$ queries, and gave an algorithm that uses $O(5^k(\log n)^{\lceil\log k\rceil})$ queries.
Their lower bound is the first superpolynomial lower bound for $\Tarski$, ruling out polynomial-query algorithms.
Subsequently, \cite{LMYZ26b} extended this lower bound to quantum algorithms, and \cite{Zol26} improved the deterministic lower bound to $\Omega\big((\log n)^{2+\lfloor\log_3(k/2)\rfloor}\big)$; for $k=6$, this gives $\Omega(\log^3 n)$, matching the upper bound of~\cite{CLY26}.

On the upper-bound side, the algorithm of~\cite{CGLRY26} achieves the asymptotically optimal exponent $\Theta(\log k)$ of $\log n$, but its query complexity depends exponentially on~$k$.
In comparison, \Cref{thm:main} has a quasipolynomial dependence on $k$, at the cost of an $O(\log^2 k)$ exponent of $\log n$.
Both~\cite{CLY26} and~\cite{CGLRY26} build on the framework of safe partial-information functions, which was introduced in~\cite{CLY23} to show that $\Tarski$ and its variant with a unique fixed point have the same query complexity.

For small constant $k$, matching upper and lower bounds are thus known for $k\le 4$ and $k=6$, so five was the smallest dimension in which the query complexity remained open.
As mentioned in \hyperref[sec:ai]{\emph{AI Methodology}}, we closed this gap by obtaining an $O(\log^2 n)$-query algorithm for $k=5$.
We omit the details of this algorithm, as it is not needed for the general algorithm presented here.

\section{The Recursive Algorithm}\label{sec:algorithm}

We start with an overview of the algorithm. All logarithms are to base two.
Let $f:[n]^k\rightarrow [n]^k$ be the input monotone function.
In the outer loop of the algorithm, 
we maintain an integer box 
$$[a,b]=\big\{x\in[n]^k:a\preceq x\preceq b\big\}$$ 
that satisfies the following invariant:
\begin{equation}\label{eq:corners}                  a\preceq f(a) \quad\text{and}\quad f(b)\preceq b.
\end{equation}
The full grid satisfies~\eqref{eq:corners}. By monotonicity and \eqref{eq:corners}, $f$ maps $[a,b]$ to itself. 
We say a coordinate $i\in [k]$ is a \emph{long} coordinate in $[a,b]$ if its sidelength $b_i-a_i+1\ge 3$.
If there are no long coordinates left in $[a,b]$, the problem can be solved by iterating $f$ from $a$, using at most $k+1$ queries.
So we assume without loss of generality that the number $m$ of long coordinates is positive. 

Fixing some coordinates at values in $[a,b]$ gives a \emph{slice} of $[a,b]$. 
As $f$ is monotone and maps $[a,b]$ to itself, 
  the induced function of $f$ on any slice of $[a,b]$ is also monotone and maps the slice to itself.

In \Cref{sec:cut} we describe the inner loop of the algorithm, which achieves the following: 
\begin{flushleft}
\begin{itemize}
\item[] \emph{The inner loop makes  at most $(\log n)^{O(\log k)}$
  recursive calls, each finding 
  a fixed point of the induced function of $f$ on a slice of $[a,b]$ with only $\lfloor m/2\rfloor$ many long coordinates. At the end, one can find a subbox  $[a',b']$ of $[a,b]$ such that the invariant \eqref{eq:corners} still holds and 
  at least one long coordinate $i$ of $[a,b]$ has its sidelength go down in $[a',b']$ by at least one quarter.}
\end{itemize}
\end{flushleft}
Solving the resulting recurrence proves \Cref{thm:main}; see \Cref{sec:mainproof}
for the details.

\subsection{Combining the answers to recursive calls}\label{sec:cut}

Let $[a,b]$ be the current box.
Assume that the number of long coordinates in $[a,b]$ is $m>0$. 

Let $q$ be the midpoint of $[a,b]$, where $q_i=\floor{(a_i+b_i)/2}$. Starting with $x^0=q$, we perform $T$ rounds of recursive calls to obtain a sequence $x^0,x^1,\ldots,x^T$ of points in $[a,b]$, for some parameter $T$ to be specified later. 
In round $t$, for $0\le t<T$, we choose a set $S_t$ of $\ceil{m/2}$ long coordinates of $[a,b]$ and fix each $i\in S_t$ at $x_i^t$. 
Note that, as promised earlier, this is a slice of $[a,b]$ with  $\lfloor m/2\rfloor$ many long coordinates. 
We find a fixed point $v^t$ of the induced function on this slice recursively and query $f$ at $v^t$ to obtain $x^{t+1}=f(v^t)$. Thus,
\begin{equation}\label{eq:splice}
      v_i^t=
       \begin{cases}
       x_i^t     &\text{if }i\in S_t,\\[0.3ex]
       x_i^{t+1} &\text{if }i\notin S_t.
       \end{cases}
\end{equation}
We discuss how the choice of $S_t$ is made in each round $t$ in \Cref{sec:signs}.

The following lemma is conceptually the most important component of the algorithm.
It gives a sufficient condition for reducing the sidelength of at least one long coordinate of $[a,b]$ by one quarter; 
  this lemma will guide the choice of $S_t$ in each round. 

\begin{lemma}\label{lem:cut}
Suppose that in some round $t$ we have either
\begin{equation}\label{eq:success}
  x_i^t\le \max_{t<u\le T}x_i^u\ \text{\ for every $i\in S_t$}
 \ \quad\text{or}\ \quad
 x_i^t\ge \min_{t<u\le T}x_i^u\ \text{\ for every $i\in S_t$}.
\end{equation}
Without further queries we can shrink $[a,b]$ to a subbox $[a',b']$ 
satisfying~\eqref{eq:corners} and 
\begin{equation}\label{eq:haha1}b_i'-a_i'+1\le \frac{3}{4} (b_i-a_i+1),\quad\text{for some long coordinate $i$ of $[a,b]$.}
\end{equation}
\end{lemma}
\begin{proof}
Suppose that the first condition holds; the proof under the second condition is symmetric. 

Let $H=\max_{t<u\le T}x^u$. We have $v^t\preceq H$ by~\eqref{eq:success} on the fixed coordinates $i\in S_t$ and by~\eqref{eq:splice} on the free ones $i\notin S_t$. For $t<j<T$, both $x^j$ and $x^{j+1}$ occur in the maximum, so $v^j\preceq H$ as well. Hence
\[
                    f(H)\succeq \max_{t\le j<T}f(v^j)=H .
\]
If $H_i\ge q_i$ for some long coordinate $i$ of $[a,b]$, we can finish the proof by setting $a'=H$ and $b'=b$: 
\eqref{eq:corners} still holds and it is easy to verify \eqref{eq:haha1}  on $i$. 

Otherwise,   $H_i<q_i$ on every long coordinate $i$ of $[a,b]$. Let $D=\min_{u\in [T]}x^u$. By~\eqref{eq:splice},  we have $D\preceq v^j$ for $1\le j<T$. The same holds for $j=0$ since $D\preceq x^1$ and $D_i\le H_i<q_i$ for all $i\in S_0$. Thus $$f(D)\preceq\min_{0\le j<T} f(v^j)=D,$$ and we
  can finish the proof by setting $a'=a$ and $b'=D$.
In this case, \eqref{eq:corners} still holds and every long coordinate $i\in S_0$ shrinks by at least one quarter using that $D_i\le H_i<q_i$ for all $i\in S_0$.
\end{proof}

\subsection{Choosing the coordinates}\label{sec:signs}

It suffices to have one round $t$ in which all coordinates we fix satisfy the same alternative in~\eqref{eq:success}. The first alternative fails on a coordinate precisely when its current value is strictly larger than every later value. The second fails for a strict minimum. This suggests the following problem on a single sequence of integers.

\def\Alg{\textsc{Alg}}
\def\Rule{\cal{R}}

\begin{definition}[Sign rules]\label{def:signs}
Given two positive integers $n$ and $T$, 
an $(n,T)$-\emph{sign rule} $\Rule$ is a map 
  $$\calR:\bigcup_{i\in [T]} [n]^i\rightarrow \{\pm\},$$ i.e., $\calR$ maps any sequence $z_0,\ldots,z_t\in [n]$ with $t:0\le t<T$ to a sign $\calR(z_0,\ldots,z_t)\in \{\pm\}$.

Given any sequence $z_0,\ldots,z_T\in [n]$, letting $\sigma_t=\calR(z_0,\ldots,z_t)\in \{\pm\}$ for each $t=0,\ldots,T-1$, we say that 
  $\calR$ \emph{fails} in
  round $t$ on the sequence $z_0,\ldots,z_T\in [n]$ if
\[
 \left(\sigma_t=+\ \text{ and }\ z_t>\max_{t<u\le T}z_u\right)
 \quad\text{or}\quad
 \left(\sigma_t=-\ \text{ and }\ z_t<\min_{t<u\le T}z_u\right),
\]
and we say that $\calR$ \emph{succeeds}  in round $t$ on the sequence $z_0,\ldots,z_T$ otherwise.
\end{definition}

In other words, a $+$ sign $\sigma_t$ asks for one later value at least as large as $z_t$ for the sign rule $\calR$ to succeed, and a $-$ sign $\sigma_t$ asks for one at most as large. If the same $z_t$ occurs again after round $t$ (i.e., $z_u=z_t$ for some $u>t$), either sign succeeds. We prove the following lemma in \Cref{sec:sequence}.

\begin{lemma}\label{lem:signs}
For every $n\ge 3$ and $k\ge 2$, there exist an integer $T=(\log n)^{O(\log k)}$ and an $(n,T)$-sign rule $\calR$ that fails in at most $T/(2k)$ many rounds on any sequence $z_0,\ldots,z_T\in [n]$. Moreover, $\calR$ can be implemented efficiently: there is a deterministic algorithm that, 
  given any  $z_0,\ldots,z_t\in [n]$, 
  runs in time polynomial in $T$ and returns $\calR(z_0,\ldots,z_t)$.\end{lemma}

\subsection{Proof of \Cref{thm:main}}\label{sec:mainproof}

We are ready to prove \Cref{thm:main} assuming 
\Cref{lem:signs}.
The algorithm starts by setting the box $[a,b]$ to be the full grid $[n]^k$, which satisfies the invariant \eqref{eq:corners}.

Assume that the current box $[a,b]$ satisfies \eqref{eq:corners} and has $m>0$ long coordinates. 
The inner loop sets $x^0$ to be the midpoint of $[a,b]$ and starts a fresh copy of the sign rule on each of the $m$ long coordinates of $[a,b]$.
For each $t=0,\ldots,T-1$, the inner loop proceeds as follows:
\begin{flushleft}\begin{enumerate}[label=\arabic*.,leftmargin=2em]
\item For each long coordinate $i$ of $[a,b]$, apply the sign rule to $x_i^0,\ldots,x_i^t$.\vspace{-0.1cm}
\item Take the majority sign, breaking ties in favor of $+$. Let $S_t$ consist of the first $\ceil{m/2}$ long coordinates of $[a,b]$ with this sign, in index order.
\item Fix each coordinate $i\in S_t$ at  $x^t_i$. Find $v^t$ recursively as in \Cref{sec:cut} and set $x^{t+1}=f(v^t)$.
\end{enumerate}\end{flushleft}
Over the $m$ sequences, there are at most $mT/(2k)\le T/2$ failures. So some round $t$ has no failure on any of its fixed coordinates. Their common sign gives one of the two conditions in~\eqref{eq:success}. We can find such a round by scanning the outputs backwards, maintaining the maximum and minimum of each suffix. %
At the end of the inner loop, we apply 
\Cref{lem:cut} to obtain a subbox $[a',b']$ of $[a,b]$ that satisfies the conditions of \Cref{lem:cut}, and 
repeat the outer loop using $[a',b']$ as the new $[a,b]$.

It is easy to see that within $O(k\log n)$ iterations of the outer loop, we must reach a box $[a,b]$ that still satisfies \eqref{eq:corners} but has no long coordinates left. At this point, we can iterate $f$ from the lower corner $a$ until a fixed point of $f$ is reached, using at most $k+1$ queries. %

Let $Q(m)$ bound the number of queries needed to find a fixed point in any box $[a,b]$ of $[n]^k$ with at most $m$ long coordinates. We have $Q(0)\le k+1$ for the base case and the following recurrence:
\[
    Q(m)\le k+1+O(k\log n)\,T\big(1+Q(\floor{m/2})\big).
\]
Solving the recurrence gives the claimed query bound of $Q(k)\le (\log n)^{O(\log^2 k)}$. By \Cref{lem:signs}, the running time in each call, excluding its recursive calls, is polynomial in $T$. %
A similar recurrence leads to the same bound on the running time.

\section{Assigning Signs to a Sequence}\label{sec:sequence}

\def\SignAlg{\calR^*}

We prove \Cref{lem:signs} in this section.
We start with some notation.
Given two integers $0\le a<b$, we abuse the notation and use $[a,b)$ to denote the set of integers $\{a,\ldots,b-1\}$ of size $b-a$.
We will refer to $[a,b)$ as a \emph{block} (of consecutive rounds). 
Let $z_0,z_1,\ldots,z_T\in [n]$ be a sequence and let $\sigma_0,\ldots,\sigma_{T-1}\in \{\pm\}$ be the signs assigned by a sign rule. 
For each round $t\in [0,T)$, we write 
\[
       A_t^+=\big\{y\in[n]:y<z_t\big\}
       \quad\text{and}\quad
       A_t^-=\big\{y\in[n]:y>z_t\big\}.
\]
We say $\sigma_t$ \emph{survives the test} in round $u$, for some $u>t$, if $z_u\in A_t^{\sigma_t}$, and $\sigma_t$ is \emph{refuted by the test} in round $u$ if $z_u\notin A_t^{\sigma_t}$.
So the sign rule fails on $z_0,\ldots,z_T$ in round $t$ if and only if $\sigma_t$ survives the test in round $u$ for every $u:t<u\le T$.

\def\Alg{\textsc{Alg}}

\subsection{Warmup}

Suppose that $T\ge 16\log n$ in this subsection.
We give a simple $(n,T)$-sign rule $\calR$ 
  that fails in at most $(2/3)T$ many rounds $t\in [0,T)$ on any sequence $z_0,\ldots,z_T\in [n]$.
To this end, we show how to assign signs $\sigma_t$ to rounds $t$ such that the number of rounds $t\in [0,T)$ in which $\sigma_t$ survives the \emph{single} test in round $T$ (i.e., $z_T\in A_t^{\sigma_t}$) is at most $(2/3)T$. 
(Looking ahead, the main sign rule $\calR^*$ that we develop 
  to prove \Cref{lem:signs} in \Cref{sec:hehe1}, at a high level,
  composes $O(\log k)$ copies of variants of $\calR$ described below. They run at different block scales, working together so that 
  each additional copy reduces the fraction of failing rounds by a constant factor, which gives the bound of $T/(2k)$.)

The $(n,T)$-sign rule $\calR$ is based on the multiplicative weights update method. Roughly speaking, it sets $\sigma_t$ to make sure that $A_{t}^{\sigma_t}$ are distributed 
  evenly over $[n]$ such that no matter what $z_T$ is at the end,
  the number of $A_t^{\sigma_t}$'s that contain $z_T$ will be at most $(2/3)T$.
To this end, $\calR$ maintains a weight function $W:[n]\rightarrow \mathbb{R}_{>0}$, which is initialized to be the all-$1$ function before round $0$, and uses it to assign signs as follows:
\begin{enumerate}
\item For each round $t=0,1,\ldots,T-1$:\vspace{-0.1cm}
\item \qquad Choose a sign: After $z_t\in [n]$ is revealed, set 
$$\sigma_t=\begin{cases}+ &  \text{if $W(A_t^+)\le W(A_t^-)$}\\ - & \text{if $W(A_t^+)>W(A_t^-)$}\end{cases},
$$
\qquad where $W(A)$ denotes $\sum_{y\in A} W(y)$ for a given $A\subseteq [n]$ (with $W(A)=0$ when $A$ is empty).
\item \qquad Update $W$: For each $y\in [n]$, set 
  $$W(y)\leftarrow W(y)\big(1+\mathbf{1}[y\in A_t^{\sigma_t}]\big).$$
\end{enumerate}

To analyze the performance of $\calR$, let $W_t$ denote the function $W$ at the beginning of round $t$ and $\Phi_t=W_t([n])$.
Then it is clear that $\Phi_0=n$ and $\Phi_{t+1}\le (3/2)\Phi_t $ and thus,
  $\Phi_{T}\le n(3/2)^T$.
Let $N(y)$ denote the number of $t\in [0,T)$ with $y\in A_t^{\sigma_t}$. By the updating rule of $W$, we have $$W_T(y)=2^{N(y)},\quad\text{for each $y\in [n]$.}$$ 
As a result, for any $y\in [n]$ we have 
$$N(y)=\log W_T(y)\le \log \Phi_T\le \log\big(n(3/2)^T\big)=\log n+T\log(3/2).$$
When $T\ge 16\log n$, it can be verified that  $N(y)\le (2/3)T$ for every $y\in [n]$.

\subsection{The main sign rule}\label{sec:hehe1}

Now we turn to our main sign rule $\calR^*$ and use it to prove \Cref{lem:signs}.

Let $B=16\ceil{\log n}$, and let $r$ be the smallest positive integer such that $(9/8)^r\ge 2k$. Set
\[
                 T=B^{2r}=(\log n)^{O(\log k)} .
\]
We start with an overview of how the $(n,T)$-sign rule $\SignAlg$ works.

At a high level, $\SignAlg$ runs $2r$ subroutines $\calR_1,\ldots,\calR_{2r}$. 
Each $\calR_i$, just like the warmup sign rule $\calR$ described earlier, maintains a weight function $W_i:[n]\rightarrow \mathbb{R}_{>0}$, which is set to be the all-$1$ function before round $0$.
After the initialization of $W_1,\ldots,W_{2r}$, the sign rule $\calR^*$ proceeds as follows:
\begin{enumerate}
\item For each round $t=0,1,\ldots,T-1$:\vspace{-0.1cm}
\item \qquad Reveal $z_t\in [n]$ 
 and let $h:0\le h<2r$ be the largest integer such that $B^h$ divides $t$.\vspace{-0.1cm} 
\item \qquad If $t>0$ and $h>0$ then\vspace{-0.1cm}
\item \qquad \qquad For each $i=1,\ldots,h$: Restart $\calR_i$ by resetting $W_i$ to the all-$1$ function.\footnote{This is the time when scores $s_i$ are set for each $i\le h$ (see \Cref{sec:updateweights}), which can be ignored for now.}\vspace{-0.1cm}
\item \qquad \qquad Update the weight function $W_{h+1}$ (see \Cref{sec:updateweights}).
\vspace{-0.1cm}
\item \qquad {Choose a sign} $\sigma_t\in \{\pm\}$ based on $z_t$ and $W_1,\ldots,W_{2r}$ (see \Cref{sec:choosesign}).\vspace{-0.1cm}
\item \qquad Update the weight function $W_1$ (see \Cref{sec:updateweightszero}).
\end{enumerate}
From the description of $\calR^*$ above, it is clear that each $\calR_i$ runs at a different block scale:
\begin{flushleft}\begin{enumerate}
\item $\calR_i$ restarts every $B^i$ rounds by resetting $W_i$ back to the all-$1$ function (line 4). Equivalently, partition $[0,T)$ into
$B^{2r-i}$ blocks $[a,b)$ with $a$ being a multiple of $B^i$ and $b=a+B^i$; we call these
the \emph{level-$i$ blocks of $\calR_i$}. Then $\calR_i$ runs separately on each of the level-$i$ blocks $[a,b)$:
$W_i$ is the all-$1$ function at the start of round $a$ and after the block ends in round $b-1$, $W_i$ is reset to the all-$1$ function at the beginning of round $b$.

\item The weight function $W_1$ of $\calR_1$ is updated every round on line 7.
For $i>1$, the weight function $W_i$ of $\calR_i$ is only updated at the beginning of round $t$ when $B^{i-1}$ divides $t$: It is reset to the all-$1$ function  on line 4  if $i\le h$, and is updated on line 5 as $W_{h+1}$ if $i=h+1$.  

\item The goal of each $\calR_i$, when running on a level-$i$ block $[a,b)$, is to make suggestions (by casting votes; see \Cref{sec:choosesign}) on the sign $\sigma_t$ of each round $t\in [a,b)$, aiming to use the test in round $b$ to refute as many $\sigma_t$ in rounds $t\in [a,b)$ as possible. This setting, thus, is the same as that of $\calR$ in the warmup, by identifying the level-$i$ block $[a,b)$ as $[0,T)$ there, with two exceptions: 
\begin{itemize}
\item $\sigma_t$ may not always be assigned according to the suggestion of $\calR_i$ (as discussed below in \Cref{sec:choosesign}, the vote of $\calR_i$ can be overruled by votes of other subroutines); and \item $\calR_i$ should focus on rounds $t\in [a,b)$ that have \emph{not} been refuted by tests performed by lower-level subroutines $\calR_j$ with $j<i$ so far. (Intuitively, this is how $\calR^*$ can achieve the exponential dependence on $r$ at the end.)
\end{itemize}
These considerations make the update of both $W_1$ and $W_{h+1}$ described below in \Cref{sec:updateweightszero} and \Cref{sec:updateweights} more involved compared to the warmup.
\end{enumerate}\end{flushleft}

To visualize the blocks and their relationship, it may be useful for the reader to consider the full $B$-ary tree $\cal{T}$ of height $2r$. The tree has $T=B^{2r}$ leaves, which correspond to the rounds $0, 1, \ldots, T-1$. Each node of $\cal{T}$ at height $i$ has $B_i$ leaves in its subtree and corresponds to a level-$i$ block $[a,a+B^i)$ that contains the rounds corresponding to these leaves. The nodes at height $i$ induce a partition of $\{0,\ldots,T-1\}$ into blocks of size $B^i$.

To finish the description of $\calR^*$, 
 we give details below about how $\sigma_t$ is determined by $W_1,\ldots,W_{2r}$ in \Cref{sec:choosesign} and then how the weight functions are updated in \Cref{sec:updateweightszero}
 and \Cref{sec:updateweights}.\medskip

\subsubsection{Choose a sign}\label{sec:choosesign}
For each round $t\in [0,T)$, 
  after $z_t\in [n]$ is revealed, 
each subroutine $\calR_i$ votes for a sign based on $W_i$ in the same way as $\calR$ does in the warmup: 
\begin{quote}
    $\calR_i$ votes for $+$ if $W_i(A_t^+)\le W_i(A_t^-)$, and votes for $-$ if $W_i(A_t^+)> W_i(A_t^-)$.
\end{quote}
At the end, the sign is set to be $\sigma_t=+$ if at least $r$ many $\calR_i$ vote for $+$, and $\sigma_t=-$ otherwise.

We write $\sigma_t^i\in \{\pm\}$ to denote the vote of $\calR_i$ in round $t$.
We say $\calR_i$ is \emph{overruled} in round $t$ if $\sigma_t$ is set to be opposite of its vote (i.e., $\sigma_t\ne \sigma_t^i$) at the end.
After the votes $\sigma_t^i$ are cast and $\sigma_t$ is chosen, we write $p_i(t,y)$, for each $i\in [2r]$ and $y\in [n]$, to denote
$$
p_i(t,y)=\begin{cases}
{\mathbf 1}[y\in A_t^{\sigma_t}] &\text{if $\sigma_t=\sigma^i_t$}\\
1/2 &\text{if $\sigma_t\ne \sigma^i_t$}\end{cases}.
$$

\subsubsection{Update the weight function $W_{1}$}\label{sec:updateweightszero}

In each round $t$ on line 7, $W_1$ of $\calR_1$ is updated using $p_1(t,\cdot)$ as follows:
$$
W_1(y)\leftarrow   
W_1(y)\big(1+p_1(t,y)\big),\quad
\text{for every $y\in [n]$.}
$$

\subsubsection{Update the weight function $W_{h+1}$}\label{sec:updateweights}

To describe how $W_{h+1}$ is updated for a given $h>0$, we introduce a \emph{score} $s_i(t)$ for each $i:0\le i\le 2r$ and $t\in [0,T)$, where 
$s_0(t)$ is set to be $1$ for every $t\in [0,T)$ before round $0$.

Given an $i\in [2r]$ and a level-$i$ block $[a,b)$,
  scores $s_i(t)$ for $t\in [a,b)$ are set at the beginning of round $b$, after $z_b$ is 
  revealed and $\calR_i$ has restarted on line 4 (see the footnote there); 
  for the special case when $b=T$, even though the loop of $\calR^*$ ends before round $T$, we set scores
  $s_i(t)$ of $t\in [a,b)$ in the same way after $z_T$ is revealed in round $T$. This is needed for the analysis only. 

Formally, after $z_b$ is revealed at the beginning of round $b$,
we set  %
$$
s_i(t)=s_{i-1}(t)\cdot p_i(t,z_b),\quad\text{for each $t\in [a,b)$.}
$$
Note that on line 4, we restart and set scores from lower to higher levels so $s_{i-1}(t)$ has already been set before we set $s_i(t)$ as above.
Equivalently, $s_i(t)$ is set to be $0$ if $\sigma_t$ has been refuted by at least one of the tests run by $\calR_j$, $j\le i$, whose vote for $\sigma_t$ was not overruled; otherwise, $s_i(t)$ is set to be $1/2^\ell$, where $\ell$ is the number of $j\le i$ such that the vote of $\calR_j$ on $\sigma_t$ was overruled.
But the recursive formula will be more helpful in the analysis later.

Now we are ready to describe how $W_{h+1}$ is updated in round $t$, when $B^{h}$ divides $t$ but not $B^{h+1}$.
Let $C=[a,b)$ be the unique level-$h$ block with $b=t$.
Notice that in round $t$, after $z_t$ is revealed, scores $s_h(t')$ have already been set for all $t'\in [a,b)$.
 For each $y\in[n]$, we set
\begin{equation}\label{eq:g}
g_C(y)=\frac{\sum_{t'\in C }s_{h}(t')\cdot p_{h+1}(t',y)}{\sum_{t'\in C }s_{h}(t')},
\end{equation}
with $g_C(y)=0$ by default if the denominator is $0$.
So $g_C(y)$ is the weighted  average of $p_{h+1}(t',y)$ using $s_h(t')$ as weights.
Given $g_C(y)$, we update $W_{h+1}$  as follows:
$$
W_{h+1}(y)\leftarrow W_{h+1}(y)\bigl(1+g_{C}(y)\bigr).
$$

\subsection{Proof of \Cref{lem:signs}}

Fix any sequence $z_0,\ldots,z_T\in[n]$ and consider the execution of $\calR^*$ on it, including setting scores in round $T$ after $z_T\in [n]$ is revealed.
We first bound the average score in each block.

\begin{lemma}\label{lem:average}
For every $i\in[2r]$ and every level-$i$ block $I=[a,b)$, we have
\[
   \frac{1}{|I|}\sum_{t\in I}s_i(t)\le (2/3)^i .
\]
\end{lemma}
\begin{proof}
We prove the lemma by induction on $i$. 
We start with the base case when $i=1$.

Let $I=[a,b)$ be a level-$1$ block, so $b=a+B$. 
Let $W^{(0)}$ be the all-$1$ function, which is $W_1$ after $\calR_1$ restarts at the
beginning of round $a$, and for each $m\in[B]$ let $W^{(m)}$ be the weight function
$W_1$ at the end of round $a+m-1$.
Then $W^{(0)}([n])=n$ and using the updating rule of $W_1$, we have 
  $$W^{(m+1)}([n])\le (3/2)\cdot W^{(m)}([n])\quad\text{\ and thus,\ }\quad W^{(B)}([n])\le n(3/2)^B.$$
On the other hand,
$$
\log W^{(B)}(y)=\log\left(\prod_{t\in [a,b)} \big(1+p_1(t,y)\big)\right)\ge 
\sum_{t\in [a,b)} p_1(t,y).
$$
As a result, no matter what $z_b\in [n]$ is, we have 
$$
\sum_{t\in [a,b)} s_1(t)=
\sum_{t\in [a,b)} p_1(t,z_b)
\le \log \big(n(3/2)^B\big)
=\log n + B\log (3/2)\le 2B/3
$$
where we used $\log(1+x)\ge x$ for $x\in [0,1]$ and the choice of $B\ge 16\log n$.

The induction step is similar.
Let $i>1$ and  $I=[a,b)$ be a level-$i$ block, and let $C_1,\ldots,C_B$ be the level-$(i-1)$
blocks contained in $I$, in increasing order. Let $W^{(0)}$ be the all-$1$ function, which is $W_i$ after $\calR_i$ restarts at the beginning of round $a$, and let 
\[
   W^{(m)}(y)=W^{(m-1)}(y)\big(1+g_{C_m}(y)\big),\quad\text{for each $m\in[B]$ and $y\in[n]$.}
\]
Here $g_{C_m}$ is given by \eqref{eq:g} with $h=i-1$. While the function $g_{C_B}$ is not used by $\calR^*$,
since $\calR_i$ restarts in round $b$, we define it using the same formula \eqref{eq:g}.
It is clear that $W^{(m-1)}$, for each $m\in [B]$, is the function
  with which $\calR_i$ votes in every round of $C_m$.
  
Fix $m\in[B]$ and $t\in C_m$. We claim that \begin{equation}\label{eq:half}
   \sum_{y\in[n]}W^{(m-1)}(y)\cdot p_i(t,y)\le \frac12\sum_{y\in[n]}W^{(m-1)}(y).
\end{equation}
To see this, note that if $\calR_i$ is overruled in round $t$, then $p_i(t,\cdot)\equiv 1/2$ and
\eqref{eq:half} holds. Otherwise, the
left-hand side is $W^{(m-1)}(A_t^{\sigma_t})$; since $A_t^+$ and $A_t^-$ are disjoint,
  $\calR_i$ voted for the one of smaller weight, and the vote of $\calR_i$ was adopted, \eqref{eq:half} follows. 

As $g_{C_m}$ is either zero or a weighted average of 
$p_i(t,\cdot)$ over $t\in C_m$, it follows from \eqref{eq:half} that
\[
  W^{(m)}([n])\le \frac32 W^{(m-1)}([n])
   \quad\text{\ and thus,\ }\quad
   W^{(B)}([n])\le n(3/2)^B .
\]
Comparing the weight of any single $y\in[n]$ with the total gives
\[
   \prod_{m\in[B]}\big(1+g_{C_m}(y)\big)=W^{(B)}(y)\le n(3/2)^B .
\]
We have $0\le g_{C_m}(y)\le 1$. Using $\log(1+x)\ge x$ for $x\in[0,1]$, we have
\begin{equation}\label{eq:average}
   \frac1B\sum_{m\in[B]}g_{C_m}(y)\le \frac{\log n}{B}+\log(3/2)
      <\frac23,
\end{equation}
using $B\ge 16\log n$.
Finally, the definition of scores $s_i(t)$ of $t\in I$ gives
\begin{align*}
\sum_{t\in I} s_i(t)=
   \sum_{m\in [B]}\sum_{t\in C_m}s_i(t)&=\sum_{m\in [B]}\sum_{t\in C_m}s_{i-1}(t)\cdot p_i(t,z_b)\\
      &=\sum_{m\in [B]}g_{C_m}(z_b)\sum_{t\in C_m}s_{i-1}(t)
      \le B^{i-1}(2/3)^{i-1} \sum_{m\in [B]} g_{C_m}(z_b),
\end{align*}
using the induction hypothesis on $C_m$ in the last step. Applying \eqref{eq:average} with $y=z_b$, we have
\[
   \sum_{t\in I}s_i(t)\le B^{i-1}(2/3)^{i-1}\cdot\frac23 B=|I|\,(2/3)^i .\qedhere
\]
\end{proof}

\begin{proof}[Proof of \Cref{lem:signs}]
The sign $\sigma_t$ chosen on line~6 depends only on $z_0,\ldots,z_t$, so $\calR^*$
is a sign rule.

Let $E$ be the number of rounds in which $\calR^*$ fails, and let $t$ be such a
round. Then $\sigma_t$ survives the test in round $u$ for every $u>t$. In
particular, for every $i\in[2r]$, we have $z_b\in A_t^{\sigma_t}$ for the level-$i$
block $[a,b)$ containing $t$, and hence $p_i(t,z_b)=1$ if $\calR_i$ is not overruled
in round $t$ and $p_i(t,z_b)=1/2$ if it is. At most $r$ subroutines are overruled in
round $t$. Therefore, we have
$s_{2r}(t)\ge 2^{-r}$. 

Applying \Cref{lem:average} to the level-$2r$ block $[0,T)$
yields
\[
   E\cdot 2^{-r}\le \sum_{t\in[0,T)}s_{2r}(t)\le T\,(2/3)^{2r},
   \quad\text{\ and thus,\ }\quad
   \frac ET\le (8/9)^r\le \frac1{2k}.
\]

It remains to show that $\calR^*$ can be implemented in time polynomial in $T$. 
We first note that every number used in $\calR^*$ can be encoded in binary using a small number of bits each: every $p_i(t,y)$ is in $\{0,1/2,1\}$;  every score $s_i(t)$ is either $0$ or $1/2^\ell$ for some $\ell\le r=O(\log k)$; 
every $g_C(y)$ can be encoded in $O(r+\log T)$ bits; every $W_i(y)$ can be encoded in $O(B(r+\log T))$ bits.
The only nontrivial part of the implementation of $\calR^*$ is that we cannot afford to store a weight function $W_i(\cdot)$ in the straightforward way as an array of $n$ entries, given that $n$ in general can be much larger than $T$. 
Instead, we note that $p_i(t,\cdot)$, as a function of $y\in [n]$, changes value at most once as $y$ increases, namely at $z_t$.
As a result, $g_C(\cdot)$
  is a piecewise constant function with at most $T+1$ pieces: its breakpoints are elements $z_t$ of the input sequence.
From the update rules of the weight functions $W_i$, it follows that every $W_i$ is also a piecewise constant function whose breakpoints are
elements $z_t$ of the input sequence, and thus it has at most $T+1$ pieces.
So we can store $W_i(\cdot)$ using the start, end, and value of each piece with $O((T+1)(\log n+B(r+\log T)))$ bits in total,
  which is polynomial in $T$.
This representation of $W_i(\cdot)$ can be used efficiently for voting  because all we need there is to compute  $W_i(A)$ for a given interval $A$ of $[n]$.
\end{proof}

\section*{AI Methodology}\phantomsection\label{sec:ai}
The authors initially focused on obtaining an $O(\log^2 n)$-query algorithm for five-dimensional $\Tarski$. At the time, five was the smallest dimension in which the known upper and lower bounds on query complexity did not match. What made this case compelling was a barrier to the standard approach of binary search on a prescribed coordinate: each step requires solving a four-dimensional $\TarskiStar$ instance, yet the $\Omega(\log^2 n)$ lower bound for a single such instance already matches the target bound for the whole algorithm. The authors hoped that overcoming this barrier would lead to a new approach that generalizes to higher dimensions.

After many rounds of exploration, GPT-6.3, building on research notes by GPT-6.2 and GPT-6, found an $O(\log^2 n)$-query algorithm for five-dimensional $\Tarski$.
A key idea suggested by this algorithm was to adaptively choose the coordinate on which to make progress next, instead of committing to a prescribed coordinate as in the standard binary search.

The authors then asked GPT-6.3 whether this adaptivity %
could be combined with the recursion underlying the previous best upper bound. In the resulting algorithm,   the choice of which half of the coordinates to recurse on in the next round is made by a sign rule. This rule  takes the results from previous recursive calls as input and is
based on the multiplicative weights update method.
Although the final solution is technically quite different from the five-dimensional algorithm, the latter played an important conceptual role in guiding the exploration. %

The authors independently verified all AI-generated arguments and rewrote the algorithm and all proofs presented in this paper; the authors take full responsibility for its content.
\clearpage
\bibliographystyle{alpha}
{\bibliography{ref}}
\end{document}